\documentclass[longauth]{aa}  

\usepackage{graphicx}
\usepackage{txfonts}
\usepackage{booktabs}
\usepackage{subcaption}
\usepackage{xcolor}
\usepackage[hidelinks]{hyperref}
\bibpunct{(}{)}{;}{a}{}{,}
\def\aap{A\&A}
\begin{document} 

\title{Revisiting the inner disk of DI Cha A with VLTI/MATISSE:\\
The inner gap and hot dust distribution}
\titlerunning{Modelling of DI Cha based on VLTI/MATISSE observations}

\author{
  T. Juhász\inst{1,2}
  \and J. Varga\inst{1}
  \and P. Ábrahám\inst{1,2,3}
  \and Á. Kóspál\inst{1,2}
  \and F. Lykou\inst{1}
  \and A. Moór\inst{1}
  \and F. Cruz-Sáenz de Miera\inst{4}
  \and J.-C. Augereau\inst{5}
  \and R. van Boekel\inst{6}
  \and P. A. Boley\inst{6}
  \and P. Cruzalèbes\inst{7}
  \and W. C. Danchi\inst{8}
  \and Th. Henning\inst{6}
  \and M. Hogerheijde\inst{9,10}
  \and B. Lopez\inst{7}
  \and A.~Matter\inst{7}
  \and E. Pantin\inst{11}
  \and L. B. F. M. Waters\inst{12}
  \and G. Weigelt\inst{13}
  \and S. Wolf\inst{14}
  \and G. Yoffe\inst{15}
}

\institute{
  Konkoly Observatory, HUN-REN Research Centre for Astronomy and Earth Sciences,
  MTA Centre of Excellence, Konkoly-Thege Mikl\'os \'ut 15-17,
  1121 Budapest, Hungary
  \and
  Institute of Physics and Astronomy, ELTE Eötvös Loránd University,
  Pázmány Péter sétány 1/A, 1117 Budapest, Hungary
  \and
  Institute for Astronomy (IfA), University of Vienna,
  T\"urkenschanzstrasse 17, A-1180 Vienna, Austria
  \and
  Univ Toulouse, CNES, CNRS, IRAP, Toulouse, France
  \and
  Univ. Grenoble Alpes, CNRS, IPAG,
  38000 Grenoble, France
  \and
  Max Planck Institute for Astronomy,
  Königstuhl 17, D-69117 Heidelberg, Germany
  \and
  Université Côte d’Azur, Observatoire de la Côte d’Azur,
  CNRS, Laboratoire Lagrange, France
  \and
  NASA Goddard Space Flight Center, Astrophysics Division,
  Greenbelt, MD 20771, USA
  \and
  Leiden Observatory, Leiden University,
  P.O. Box 9513, 2300 RA Leiden, the Netherlands
  \and
  Anton Pannekoek Institute for Astronomy,
  University of Amsterdam, the Netherlands
  \and
  AIM, CEA, CNRS, Université Paris-Saclay,
  Université Paris Diderot, Sorbonne Paris Cité,
  F-91191 Gif-sur-Yvette, France
  \and
  Institute for Mathematics, Astrophysics and Particle Physics,
  Radboud University, P.O. Box 9010,
  MC 62 NL-6500 GL Nijmegen, the Netherlands
  \and
  Max-Planck-Institut für Radioastronomie,
  Auf dem Hügel 69, 53121 Bonn, Germany
  \and
  Institute of Theoretical Physics and Astrophysics,
  University of Kiel, Leibnizstr. 15,
  24118 Kiel, Germany
  \and
  Weizmann Institute of Science, Rehovot 7610001, Israel
}

\date{}

\abstract{
{\textit{Context.} Infrared interferometry provides unique access to the innermost astronomical unit scales of protoplanetary disks, where terrestrial planet formation is expected to occur. Previous infrared interferometric observations of the
young K0-type star DI~Cha~A with the Very Large
Telescope Interferometer (VLTI) suggested a radially
structured disk with a compact hot inner dust component
separated from the outer disk by a gap several au wide.}

{\textit{Aims.} We aim to refine the inner disk structure of
DI~Cha~A using new multiwavelength $L$-, $M$-,
and $N$-band interferometric observations obtained
with the Multi AperTure mid-Infrared SpectroScopic
Experiment (MATISSE) at the VLTI, test the robustness
of the previously proposed gapped disk structure,
and better constrain the geometry of the hot
inner dust component.}

{\textit{Methods.} Based on our previous radiative transfer model, we refined the disk geometry and dust properties with RADMC-3D. Synthetic interferometric observables and spectral energy distributions were calculated and compared with the observations. We also interpreted the observed visibilities
using a simple geometric approximation.}

{\textit{Results.} The new MATISSE observations confirm the previously inferred two-component disk structure. The positions of the $N$-band visibility minima
indicate a characteristic radius of approximately
2--3~au for the extended emission. The refined model places the inner dust component between approximately 0.19 and 0.25~au and the inner edge of the outer disk at approximately 2.4~au. In contrast to the previous model, the hot inner component can be reproduced with a disk-like geometry, characterised by a scale height of $H = 0.05$~au at its inner radius, without requiring the extreme vertical extension previously inferred. The model simultaneously reproduces the main characteristics of the $L$-, $M$-, and $N$-band visibilities as well as the infrared spectral energy distribution.}

{\textit{Conclusions.} The new MATISSE observations strengthen
the evidence for a radially structured, gapped dust disk around
DI~Cha~A and demonstrate that its hot inner dust component can
be reproduced with a substantially less vertically extended
geometry than in the previous model. While the origin of the gap remains uncertain, its large radial extent suggests that a system of multiple planets, rather than a single embedded planet, may be responsible for its formation.}
}

\maketitle

\section{Introduction}

Infrared interferometry provides access to the innermost astronomical unit scales of protoplanetary disks, revealing structures that cannot be spatially resolved with conventional imaging techniques \citep[e.g.][]{dullemond2010}. Early studies with the Mid-infrared Interferometric instrument (MIDI) and the Precision Integrated-Optics Near-infrared Imaging ExpeRiment (PIONIER) at the Very Large Telescope Interferometer (VLTI) already revealed sub-au to au-scale structures and provided important constraints on the geometry of the inner disk regions \citep[e.g.][]{menu2015,lazareff2017}. The second-generation VLTI instrument MATISSE (Multi AperTure mid-Infrared SpectroScopic Experiment), with simultaneous $L$-, $M$-, and $N$-band capabilities, now enables a more complete characterisation of hot inner dust, cooler outer regions, and mineralogical features \citep{lopez2022}.

DI Cha A is a K0-type pre-main-sequence star in the Chamaeleon I star-forming region and the brightest member of a hierarchical quadruple system \citep{schmidt2013}. Its closest companion, DI~Cha~D, is located at a separation of approximately 0.2\arcsec, while the DI~Cha~B-C binary, whose components are separated by 0.06\arcsec, lies approximately 4.6\arcsec\ from the primary \citep{schmidt2013,juhasz2022}. In the VLTI/MIDI atlas of \citet{varga2018}, DI~Cha~A was identified as one of the sources showing evidence for an inner dust-depleted region. Based on MIDI and PIONIER data, \citet{juhasz2022} subsequently proposed a radially structured disk consisting of a hot inner dust component, an extended dust-depleted region, and an outer disk with a puffed-up inner rim. While the interferometric data alone did not uniquely determine the disk geometry, fitting the spectral energy distribution (SED) ruled out a single-component disk model and required a two-component structure.

The limited wavelength coverage and $uv$-plane sampling of the earlier interferometric observations left degeneracies between different plausible disk configurations. In particular, the detailed structure of the inner disk, the radial extent of the gap, and the morphology of the inner rim of the outer disk could not be uniquely constrained \citep{juhasz2022}.

The presence of a dust-depleted gap is particularly interesting because such structures may be associated with planet formation or other processes affecting the radial distribution of dust. In DI Cha A, the dynamical environment of a multiple stellar system provides an additional factor, as stellar companions can strongly influence circumstellar disk evolution. Tidal interactions may lead to disk truncation and can induce warps, misalignments, and other complex disk structures \citep[e.g.][]{artymowicz1994,kraus2020}, potentially affecting the morphology of the innermost disk regions probed by infrared interferometry. The previously inferred gap and puffed-up outer rim may therefore not only trace intrinsic disk evolution processes, but could also be connected to dynamical perturbations within the system.

New VLTI/MATISSE observations in the $L$, $M$, and $N$ bands now provide stronger constraints on the inner disk structure and help reduce the ambiguities associated with the earlier interferometric observations. In this work, we present a comprehensive multiwavelength interferometric study of DI Cha A. We revisit and refine the radiative transfer model developed by \citet{juhasz2022} using RADMC-3D \citep{2012ascl.soft02015D}, incorporating the new MATISSE data to obtain tighter constraints on the disk structure, in particular on the geometry of the hot inner disk, the radial extent and contrast of the gap, and the structure of the outer disk.

The paper is organised as follows. Section~\ref{sec:data}
describes the observations and data reduction.
Section~\ref{sec:results} presents the
observational constraints on the disk structure,
radiative transfer modelling, and the comparison
with the SED and interferometric observations. Section~\ref{sec:discussion} discusses the
implications of the results, and Sect.~\ref{sec:conclusions}
summarises our conclusions.

\section{Data and reduction}
\label{sec:data}

\begin{table*}
\caption{Overview of VLTI/MATISSE observations of
DI~Cha~A used in this work.}
\begin{center}
    \label{tab:obs}
    \small
    \begin{tabular}{c c c c c c c c c c}
        \hline
        \hline
         \multicolumn{7}{c}{Target} & \multicolumn{3}{c}{Calibrator}\\
        \hline
         Date and time & Instrument mode &  Res. & Seeing & $\tau_0$ & Stations & Configuration & Name & LDD & Time \\
         (UTC) & & & (\arcsec) & (ms) &  &  & & (mas)& (UTC) \\
        \hline
2022-01-22T06:56 & stand-alone & low & 0.58 & 8.90 & U1-U2-U3-U4 & UT & HD 105340 & 2.23 & 06:27 \\
2022-02-19T05:33 & stand-alone & low & 1.41 & 3.52 & U1-U2-U3-U4 & UT & HD 92682 & 2.12 & 05:05 \\
2022-03-21T01:56 & stand-alone & low & 0.81 & 4.76 & U1-U2-U3-U4 & UT & HD 92682 & 2.12 & 01:21 \\
2025-03-30T00:37 & GRA4MAT & low & 0.69 & 8.69 & K0-G2-D0-J3 & Medium (AT) & HD 105340 & 2.23 & 01:05 \\
        \hline
    \end{tabular}
\end{center}
\tablefoot{
$\tau_0$ is the atmospheric coherence time.
LDD denotes the limb-darkened diameter of the calibrator.
UTC stands for Coordinated Universal Time.
Res. indicates the spectral resolution.
}
\end{table*}

We used interferometric data obtained with MATISSE
at the VLTI, including observations from the MATISSE
Guaranteed Time Observations (GTO) programme and from
European Southern Observatory (ESO) projects
108.22KE (PI: T. Juhász), 108.22HB (PI: G. Yoffe),
and 114.27GC (PI: R. van Boekel), where PI denotes
the principal investigator. MATISSE is a four-telescope beam combiner operating in the $L$ (3--4~$\mu$m), $M$ (4.5--5.0~$\mu$m), and $N$ (8--13~$\mu$m) bands \citep{lopez2022}. It provides several spectral resolutions: low, medium, high, and very high ($R \approx 30$, 500, 1000, and 3500, respectively) in the $L$/$M$ bands, and low and high resolution ($R \approx 30$ and 220, respectively) in the $N$ band.

The observations were obtained between January 2022 and March 2025. The data set includes observations acquired in both stand-alone MATISSE and GRAVITY for MATISSE (GRA4MAT) modes, all at low spectral resolution. A summary of the observations, atmospheric conditions, telescope configurations, and calibrators is presented in Table~\ref{tab:obs}. In the N band, only 	observations obtained with the Unit Telescopes (UTs) were used for modelling, as the smaller collecting area of the Auxiliary Telescopes (ATs) results in substantially lower sensitivity, particularly at longer wavelengths where the thermal background is high. 

\begin{figure}[!ht]
\centering
\includegraphics[width=0.45\textwidth]{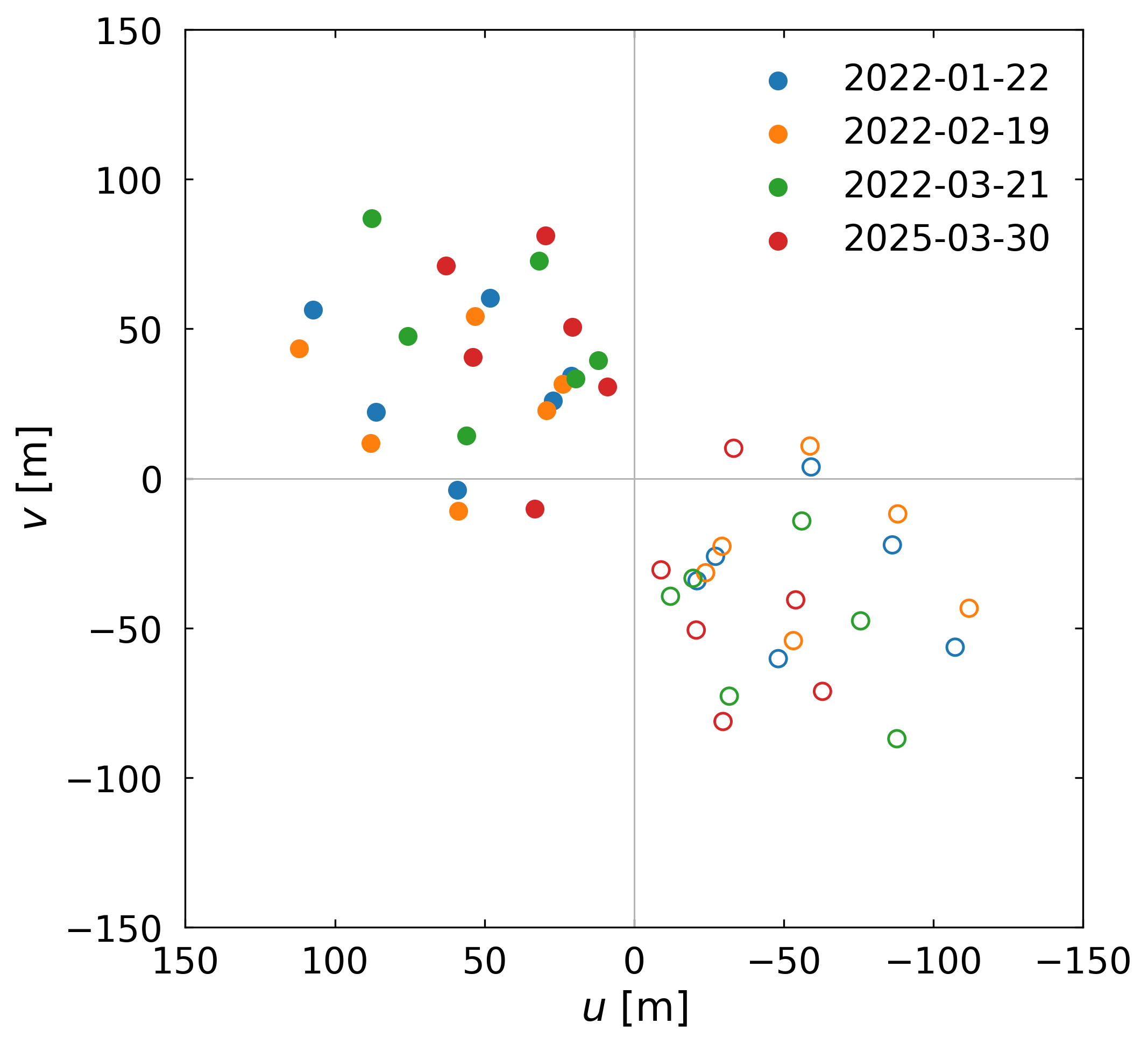}
\caption{
The $uv$ coverage of the VLTI/MATISSE observations
used in this work. Filled circles represent the observed
baselines, displayed in the $u \geq 0$ half-plane,
while open circles mark their conjugate counterparts
at $(-u,-v)$. Different colours indicate different
observing epochs.
}
\label{fig:uv_coverage}
\end{figure}

The resulting $uv$ coverage is shown in Fig.~\ref{fig:uv_coverage}. The multi-epoch data set provides a broad range of projected baseline lengths and position angles, allowing the source structure to be sampled at different spatial scales and orientations.

The calibrated interferometric observables are presented in
Appendix~A. The total and correlated flux spectra are shown
in Figs.~\ref{fig:appendix_1} and \ref{fig:appendix_2}, illustrating
the amount of flux resolved out at different projected baselines.
The spectrally resolved visibilities are presented separately
for each observing epoch in Figs.~\ref{fig:appendix_3} and
\ref{fig:appendix_4}. The corresponding closure phase spectra
are shown in Figs.~\ref{fig:appendix_5} and \ref{fig:appendix_6}
for the individual telescope triplets. The closure phases
remain close to zero within the uncertainties and therefore
do not indicate any significant asymmetry in the brightness
distribution. These diagnostic plots provide an overview
of the data quality and the main features present in the
interferometric data.

\section{Results}
\label{sec:results}

\subsection{Observational constraints on the disk structure}
\label{sec:observational_constraints}

\begin{figure}
    \centering
    \includegraphics[width=0.95\columnwidth]{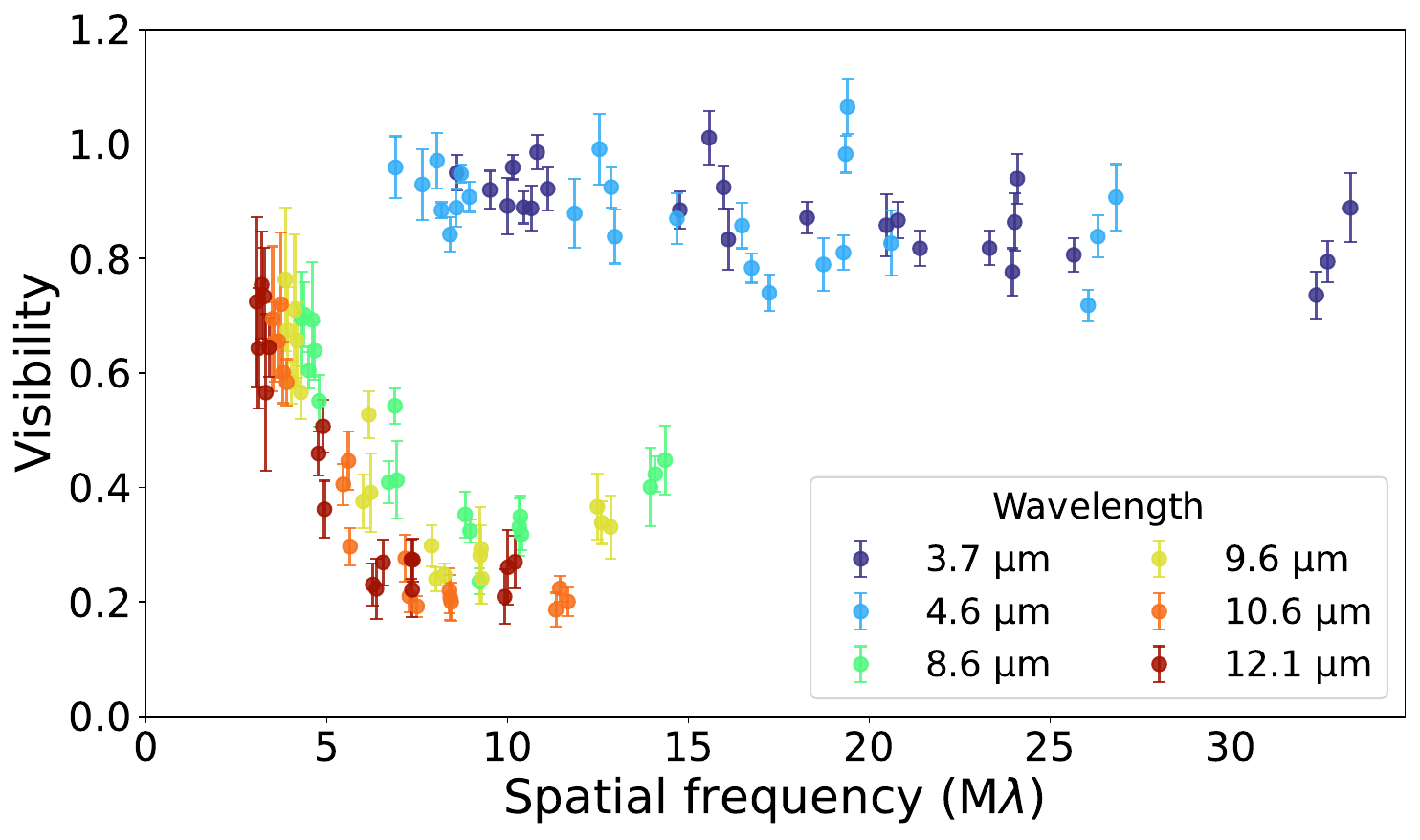}
    \caption{Observed MATISSE visibility amplitudes of DI Cha A
    as a function of spatial frequency at six representative
    wavelengths. Different colours indicate different wavelengths.
    Error bars represent the measurement uncertainties.}
    \label{fig:observed_spatial_frequency}
\end{figure}

Figure~\ref{fig:observed_spatial_frequency} shows the
observed MATISSE visibility amplitudes as a function of
spatial frequency at six representative wavelengths.
In the $L$ and $M$ bands, the visibilities remain relatively
high even at the longest sampled spatial frequencies,
indicating that the emission is dominated by a compact
component. In the $N$ band, the visibilities decrease
more steeply, reaching a minimum followed by an increase
at higher spatial frequencies.
This behaviour suggests the presence of a spatially
extended component with a ring-like brightness distribution.

To estimate the characteristic radial scale of the extended
emission, we fitted a second-order polynomial to the
visibility amplitudes around the minimum at each of the
four selected $N$-band wavelengths, weighting the data
by the inverse variance of the measurements.
The resulting minima occur at spatial frequencies of
10.65, 9.80, 9.58, and 8.48~M$\lambda$ at
8.6, 9.6, 10.6, and 12.1~$\mu$m, respectively.

Assuming that the compact component is approximately
unresolved and that the emission from the inner region
of the outer disk can be approximated by a thin circular
ring, the normalised complex visibility of the ring is
given by

\begin{equation}
    V_{\mathrm{ring}}(q)=J_0(2\pi q r),
\end{equation}

where $q=B/\lambda$ is the spatial frequency, $r$ is
the angular radius of the ring in radians, and $J_0$
is the zeroth-order Bessel function of the first kind.
If the compact component contributes sufficient flux
to keep the combined visibility positive, the minimum
of the observed visibility amplitude coincides with
the first minimum of the Bessel function.
The first minimum of $J_0(x)$ occurs at
$x \simeq 3.8317$, corresponding to the first
positive zero of $J_1(x)$.
The characteristic angular radius can then be
estimated as

\begin{equation}
    r \simeq \frac{3.8317}{2\pi q_{\mathrm{min}}}.
\end{equation}

Adopting a distance of 188.6~pc, we obtain characteristic
radii of 2.23, 2.42, 2.48, and 2.80~au at the four
wavelengths, respectively.
The increase in the inferred radius with wavelength
may reflect an increasing contribution from cooler
dust at larger radii.
These estimates are approximate owing to the finite
spatial extent of both emitting components and the
inclination of the disk.
Nevertheless, they indicate a characteristic radial
scale of approximately 2--3~au for the extended emission,
providing an observational motivation for the disk
geometry adopted in the following section.

Within the same approximation, the relative flux
contributions of the compact and extended components
can be estimated from the depth of the visibility
minimum. The combined normalised complex visibility
is given by

\begin{equation}
    V(q,\lambda) =
    f_{\mathrm{c}}(\lambda) +
    [1-f_{\mathrm{c}}(\lambda)]J_0(2\pi q r),
\end{equation}

where $f_{\mathrm{c}}(\lambda)$ is the relative flux
contribution of the compact component, including
the star and the inner dust emission.
Since $J_0(3.8317)\simeq-0.4028$, the compact
flux fraction can be estimated as

\begin{equation}
    f_{\mathrm{c}}(\lambda) \simeq
    \frac{V_{\mathrm{min}}(\lambda)+0.4028}{1.4028}.
\end{equation}

Using the visibility minima determined from the
polynomial fits, we obtain compact flux fractions
of approximately 49\%, 44\%, 40\%, and 44\%
at 8.6, 9.6, 10.6, and 12.1~$\mu$m, respectively.
The relative contribution of the extended emission
increases between 8.6 and 10.6~$\mu$m, while
a slight increase in the compact flux fraction
is inferred at 12.1~$\mu$m.

At 3.7 and 4.6~$\mu$m, we approximated the compact
flux fraction using the mean visibility amplitudes
at spatial frequencies above 25~M$\lambda$, assuming
that the extended emission is largely resolved.
The resulting flux fractions of approximately 81\%
and 82\%, respectively, indicate that the compact
component dominates the emission at shorter wavelengths. These estimates are approximate, as the compact
component itself may be partially resolved at
these spatial frequencies.
The increasing relative contribution of the extended
component towards the $N$ band is consistent with
the presence of dust at different characteristic
temperatures.

Although this wavelength dependence suggests that
the compact component contains hotter dust, its
characteristic temperature cannot be directly inferred
from the relative flux contributions.
Even after subtracting the stellar photospheric
contribution, approximated by a blackbody spectrum
using the stellar parameters listed in
Table~\ref{tab:radmc}, the available spectral
sampling does not allow us to reliably determine
the peak wavelength of the inner dust emission.

The simple geometric approach provides estimates
of the characteristic spatial scales and relative
flux contributions of the emitting components.
A more detailed description of the disk structure,
temperature distribution, and dust properties
requires radiative transfer modelling, as presented
in the following subsection.

\subsection{Radiative transfer modelling}

\subsubsection{Disk structure and dust properties}

Our radiative transfer modelling was based on the disk structure proposed by \citet{juhasz2022}, which was developed to reproduce the previous MIDI and PIONIER observations and the SED of DI~Cha~A. The aim of the present study was to re-evaluate and refine this model using the substantially improved interferometric constraints provided by the new VLTI/MATISSE observations. The broader wavelength coverage and denser $uv$-plane sampling of MATISSE allow us to test the previously inferred disk structure and to better constrain the spatial distribution of the infrared-emitting dust.

We used the RADMC-3D radiative transfer code \citep{2012ascl.soft02015D} to model the circumstellar environment of DI~Cha~A. The model consists of a central pre-main-sequence star surrounded by an axisymmetric dusty disk with two spatially separated components: a compact inner dust ring located close to the dust sublimation radius and an extended outer disk. The inner component extends from 0.19 to 0.25~au, while the outer disk starts at 2.4~au. The two components are separated by a strongly dust-depleted region, where the dust density was reduced to $10^{-12}$ of the extrapolated outer disk density profile. This negligible residual density was retained only for numerical purposes. The outer radius of the disk was fixed at 200~au, since the present study focuses on the infrared emission from the innermost disk regions, which is not expected to be sensitive to this parameter. The adopted stellar parameters, distance, inclination, and position angle were kept fixed at the values listed in Table~\ref{tab:radmc}.

The inner and outer disk components were described by independent radial surface-density profiles, following a power-law distribution:

\begin{equation}
\Sigma(R) = \Sigma_0
\left(\frac{R}{R_0}\right)^p,
\end{equation}

where $R$ is the cylindrical radius, $\Sigma_0$ is the surface-density normalisation at the reference radius $R_0$, and $p$ is the power-law exponent.

The vertical density distribution was described by a Gaussian profile:

\begin{equation}
\rho(R,z) =
\frac{\Sigma(R)}{\sqrt{2\pi}H(R)}
\exp\left[-\frac{z^2}{2H^2(R)}\right],
\end{equation}

where $z$ is the height above the disk midplane and $H(R)$ is the scale height. The underlying radial dependence of the scale height follows a power law:

\begin{equation}
H_{\mathrm{base}}(R) = H_0
\left(\frac{R}{R_0}\right)^{1+\alpha_{\mathrm{fl}}},
\end{equation}

where $H_0$ is the scale height at the reference radius $R_0$, which corresponds to the inner radius of each disk component, and $\alpha_{\mathrm{fl}}$ is the flaring index. A smooth, localised enhancement was applied to the scale height near the inner rim of the outer disk to account for its puffed-up structure. Additional truncation functions were applied to define the radial extent and inner-rim geometry of the compact dust component.

The dust properties were treated independently in the two disk components. The adopted dust mixture consists of amorphous silicates, amorphous carbon, crystalline forsterite, and crystalline enstatite. Both the relative abundances of these materials and the grain-size distributions were allowed to differ between the inner and outer disk components.

The grain-size distributions were described by power laws of the form

\begin{equation}
\frac{\mathrm{d}N}{\mathrm{d}a}\propto a^q,
\qquad
a_{\mathrm{min}}\leq a\leq a_{\mathrm{max}},
\end{equation}

where $a$ is the grain radius, $q$ is the power-law exponent, and $a_{\mathrm{min}}$ and $a_{\mathrm{max}}$ define the minimum and maximum grain sizes. Within each disk component, the same grain-size distribution was adopted for all dust species. The continuous distributions were approximated using discrete grain-size bins, with their relative mass contributions calculated by integrating the corresponding power-law distributions over each bin.

The absorption and scattering opacities were considered for the individual dust species and grain-size bins. Dust scattering was included in the radiative transfer calculations.

\subsubsection{Modelling procedure}

As a first step, we compared the new MATISSE observations with the predictions of the disk models presented by \citet{juhasz2022}, without modifying their parameters. The L-band visibilities were broadly consistent with the previously proposed gapped disk model. In the N band, however, discrepancies became apparent, particularly at the longest baselines. These spatial frequencies were not covered by the previous MIDI observations, and the new MATISSE data therefore provided additional constraints on the disk structure. Together with the limitations of the original SED fit, these discrepancies motivated a refinement of the disk model.

For each model configuration, we used RADMC-3D to calculate the dust temperature distribution and generate synthetic observables. We produced a high-resolution model spectrum, which was compared with the available photometric measurements and the Spitzer Infrared Spectrograph (IRS) spectrum. We also generated high spatial resolution model images at six representative wavelengths (3.7, 4.6, 8.6, 9.6, 10.6, and 12.1~$\mu$m). These wavelengths were chosen to sample the $L$, $M$, and $N$
bands, including the prominent silicate emission feature
around 10~$\mu$m and the surrounding spectral regions. The images were Fourier-transformed, and the resulting complex visibilities were sampled at the actual $uv$ coordinates of the MATISSE observations. The corresponding model visibility amplitudes were then compared with the measured values. Although temporal variability of the disk emission cannot be excluded, we modelled the different observing epochs together using a single, time-independent disk structure.

We evaluated the agreement between the model SED and the observations using the percentage relative root-mean-square (RMS) deviation, defined as

\begin{equation}
\mathrm{RMS}_{\mathrm{rel}} =
100\sqrt{
\frac{1}{N}
\sum_{i=1}^{N}
\left(
\frac{F_{\mathrm{mod},i}-F_{\mathrm{obs},i}}
{F_{\mathrm{obs},i}}
\right)^2
}.
\end{equation}

Here, $F_{\mathrm{mod},i}$ and $F_{\mathrm{obs},i}$ are the modelled and observed fluxes, respectively, and $N$ is the number of data points. The RMS deviations were calculated separately for the photometric measurements and the Spitzer IRS spectrum. For the interferometric observations, we calculated the reduced $\chi^2$ values at each of the six selected wavelengths. The sum of these six values was used to evaluate the overall agreement with the MATISSE visibilities.

The model parameters were adjusted manually through an iterative process, guided by their expected effects on the different observables. The visibility amplitudes are particularly sensitive to the radial distribution of the emission, and therefore the radii of the disk components were primarily constrained by the interferometric data. The shape of the SED, on the other hand, depends strongly on the vertical disk structure, surface density, dust composition, and grain-size distribution. In particular, the scale height and the surface-density normalisation have related effects on the SED and can partly compensate for each other. These parameters were therefore adjusted together.

We also modified the dust composition to improve the agreement with the observed spectrum. In particular, crystalline forsterite was introduced in addition to the dust species used in the previous model. Forsterite contributes to the mid-infrared silicate features while having a relatively low absorption opacity at shorter wavelengths compared to enstatite (Fig.~\ref{fig:dust_opacity}). Its inclusion therefore provided additional flexibility in reproducing the silicate emission features and the near-infrared excess simultaneously.

Although different parameters primarily affect different observables, their effects are not independent. In several cases, improving the agreement with the visibilities resulted in a poorer reproduction of the SED, or vice versa. We therefore evaluated both data sets simultaneously throughout the modelling process. The photometric and Spitzer RMS deviations and the sum of the six reduced $\chi^2$ values were monitored for each model. Rather than minimising a single combined objective function, we searched for a parameter combination that provided the best compromise between the spectral and interferometric constraints.

We did not use an automated optimisation algorithm or systematically explore the full parameter space. Instead, the parameters were varied based on the observed discrepancies and their expected physical effects, without predefined search ranges. Given the large number of model parameters and the computational cost of individual radiative transfer calculations, an extensive statistical exploration was beyond the scope of this study. The iterative adjustments were continued until further modifications no longer improved the overall agreement with the observations. The final model therefore represents one physically plausible solution rather than a statistically determined global best fit. Since the parameter space was not systematically explored, we cannot provide formal statistical uncertainties, and some parameters may be degenerate.

\subsubsection{Refined disk structure and dust properties}

The parameters of the refined radiative transfer model are presented in Table~\ref{tab:radmc}, together with those of the previous model by \citet{juhasz2022}. The overall two-component disk structure is preserved, but several geometrical and physical parameters have been modified. The inner dust ring is radially wider than in the previous model, while the inner edge of the outer disk has moved inwards from 3.0 to 2.4~au. The scale height of the inner dust component was reduced from 0.095 to 0.05~au, resulting in a substantially less vertically extended structure. The surface-density normalisations and radial density exponents of the two components have also been revised.

\begin{figure}[!ht]
    \centering

    \begin{subfigure}{0.45\textwidth}
        \centering
        \includegraphics[width=\linewidth]{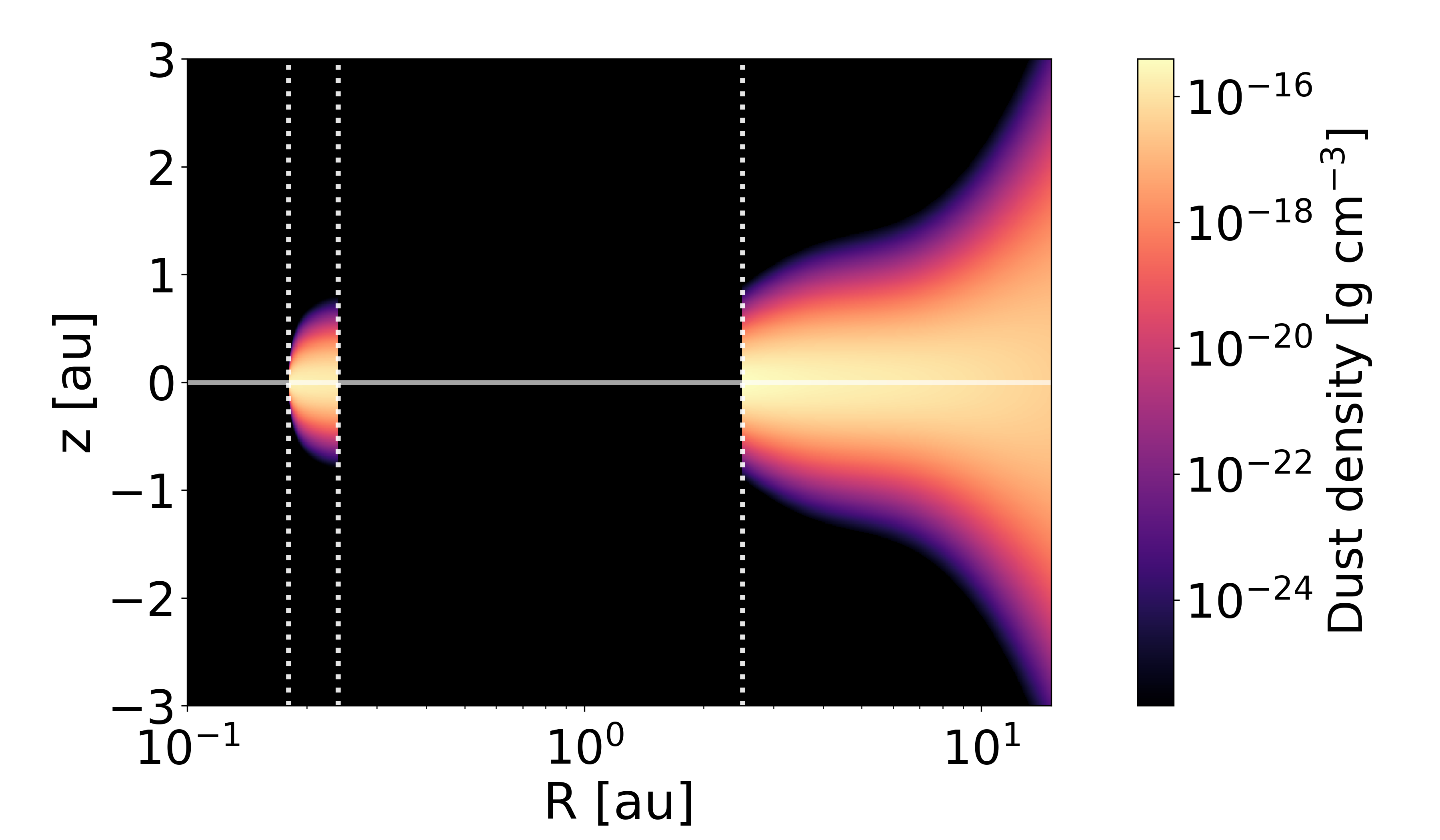}
        \caption{Dust density distribution.}
        \label{fig:cross_section_density}
    \end{subfigure}

    \vspace{0.5cm}

    \begin{subfigure}{0.45\textwidth}
        \centering
        \includegraphics[width=\linewidth]{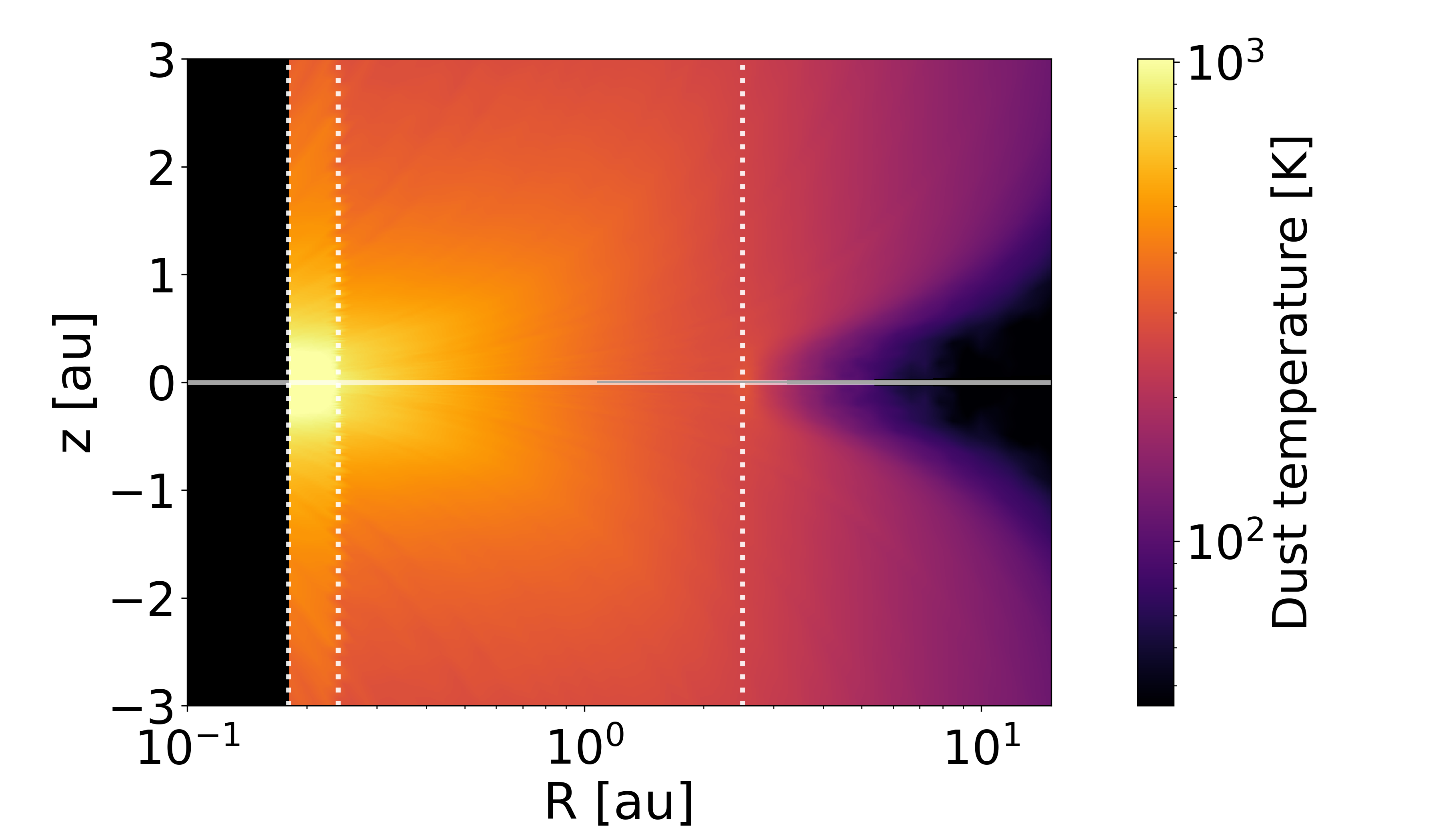}
        \caption{Dust temperature distribution.}
        \label{fig:cross_section_temperature}
    \end{subfigure}

\caption{
Cross-sectional view of the innermost region of the DI~Cha~A
circumstellar disk in our RADMC-3D model.
Panel (a) shows the dust density in g\,cm$^{-3}$,
while panel (b) shows the dust temperature in K.
Both quantities are displayed on logarithmic colour scales.
A very low, non-zero dust density was retained in the dust-depleted
region to allow the calculation and visualisation of a continuous
dust temperature distribution.
The white dotted lines indicate the radial boundaries
of the inner disk, the dust-depleted region, and the outer disk.
}
    \label{fig:cross_section}
\end{figure}

The resulting dust density and temperature distributions are shown in Fig.~\ref{fig:cross_section}. The density distribution clearly shows the compact inner dust component and the extended outer disk, separated by the strongly dust-depleted region. The temperature distribution shows the hot inner dust component and the decrease in dust temperature towards larger radii.

The dust properties have also been revised compared to the previous model. While \citet{juhasz2022} adopted the same mineralogical composition for both disk components, the refined model uses different dust mixtures for the inner and outer disks. The introduction of crystalline forsterite and the reduced contribution of enstatite result in lower total crystalline silicate fractions, particularly in the inner component. The grain-size distributions have also been modified, with smaller maximum grain sizes and different power-law exponents.

\begin{figure}[!ht]
    \centering
    \includegraphics[width=0.95\columnwidth]{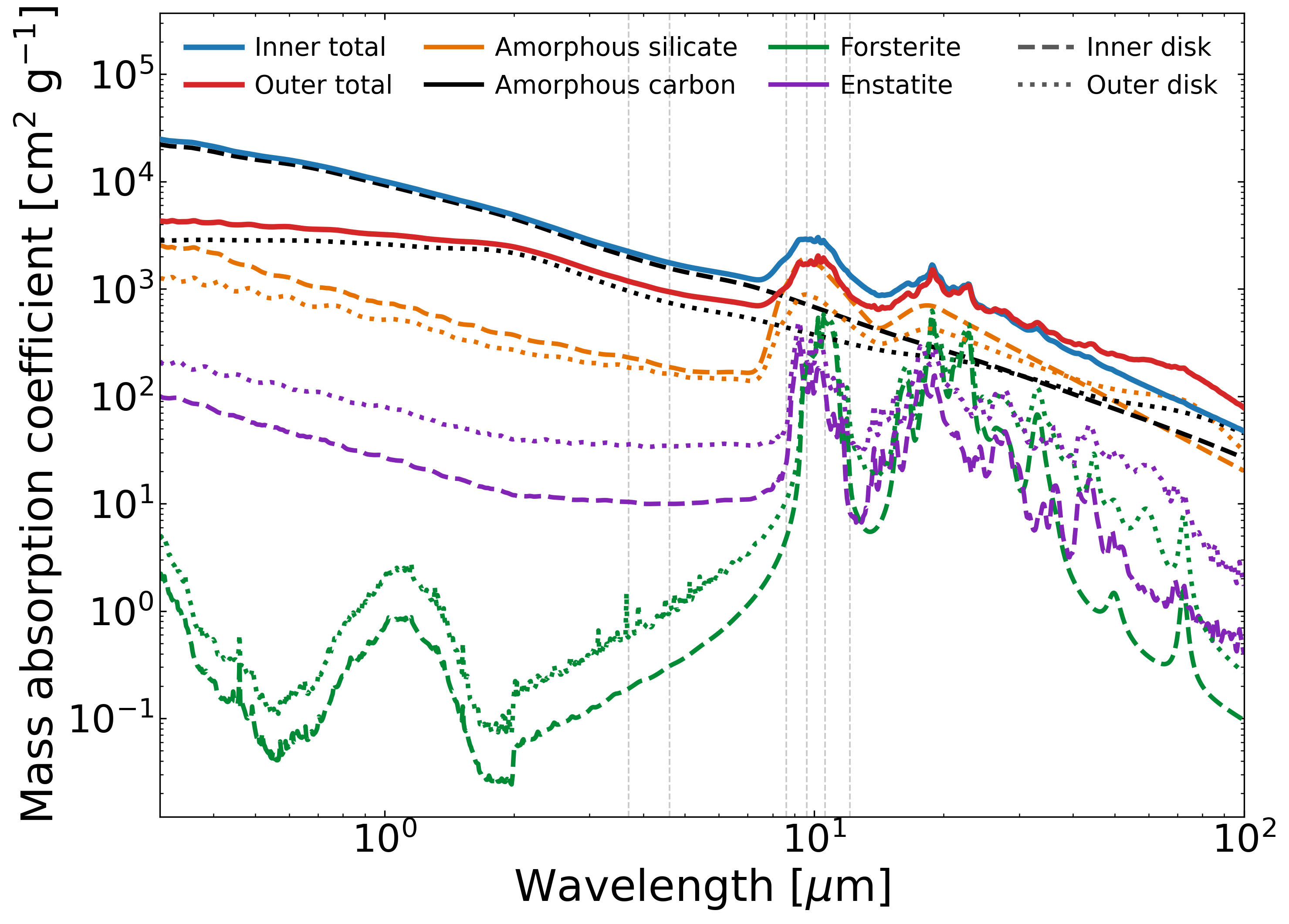}
   \caption{
Mass absorption opacities of the dust mixtures used as input
to the radiative transfer model for the inner and outer disk components.
The thick blue and red solid curves represent the total absorption
opacities of the inner and outer dust mixtures, respectively.
The other curves show the mass-weighted contributions of the
individual dust species: amorphous silicate (orange), amorphous
carbon (black), forsterite (green), and enstatite (purple).
Dashed and dotted curves correspond to the inner and outer disk
components, respectively.
The total opacity of each mixture is the sum of the contributions
from its constituent dust species.
The vertical grey dashed lines indicate the six wavelengths used
for the interferometric model comparison:
3.7, 4.6, 8.6, 9.6, 10.6, and 12.1~$\mu$m.
}
    \label{fig:dust_opacity}
\end{figure}

The mass absorption opacities of the adopted dust mixtures are presented in Fig.~\ref{fig:dust_opacity}. The inner dust mixture exhibits substantially higher absorption opacity at near-infrared wavelengths than the outer mixture. In this spectral region, the opacity is dominated by amorphous carbon, which provides a relatively smooth continuum. Around 10~$\mu$m, the broad absorption feature of amorphous silicates becomes prominent, while crystalline forsterite and enstatite contribute narrower spectral features. The different relative contributions of these materials result in distinct wavelength-dependent opacity profiles for the inner and outer disk components.

\begin{table*}[t]
\caption{Parameters of the radiative transfer models of \citet{juhasz2022} and this work.}
\label{tab:radmc}
\centering
\small
\setlength{\tabcolsep}{4pt}
\begin{tabular}{p{5.5cm}p{2.8cm}p{2.2cm}p{5.0cm}}
\hline\hline
Parameter & \citet{juhasz2022} & This work & Reference \\
\hline

\multicolumn{4}{l}{System parameters} \\
Distance ($d$)\tablefootmark{b} & 188.6 pc & 188.6 pc & \citet{bailerjones2021} \\
Inclination ($i$)\tablefootmark{b} & $29.54^\circ$ & $29.54^\circ$ & \citet{juhasz2022} \\
Position angle (PA)\tablefootmark{b} & $30.7^\circ$ & $30.7^\circ$ & \citet{juhasz2022} \\
\hline

\multicolumn{4}{l}{Stellar parameters} \\
Temperature ($T_\star$)\tablefootmark{b} & 5110 K & 5110 K & \citet{manara2017} \\
Radius ($R_\star$)\tablefootmark{b} & $3.4\,R_\odot$ & $3.4\,R_\odot$ & \citet{juhasz2022} \\
Luminosity ($L_\star$)\tablefootmark{b} & $7.2\,L_\odot$ & $7.2\,L_\odot$ & \citet{juhasz2022} \\
\hline

\multicolumn{4}{l}{Inner component parameters} \\
Inner radius ($R_\mathrm{indisk}$) & 0.19 au & 0.185 au\tablefootmark{a} & \\
Outer radius ($R_\mathrm{disk}$) & 0.21 au & 0.25 au\tablefootmark{a} & \\
Scale height ($H$) & 0.095 au & 0.05 au\tablefootmark{a} & \\
Flaring index ($\alpha_\mathrm{fl}$) & 0.0 & 0.0 & \\
Surface density at $R_\mathrm{indisk}$ ($\Sigma$; $\mathrm{g\,cm^{-2}}$) & $1\cdot10^{-2}$ & $1\cdot10^{-3}$\tablefootmark{a} & \\
Exponent of radial density profile ($p$) & $-1.0$ & $-0.2$\tablefootmark{a} & \\
\hline

\multicolumn{4}{l}{Dust species of inner component (mass fraction)} \\
Carbon & 20\% & 35\%\tablefootmark{a} & \citet{jaeger1998carbon} \\
Astrosilicate & 40\% & 50\%\tablefootmark{a} & \mbox{\citet{draine1984,laor1993}} \\
Crystalline silicate (olivine + forsterite) & 0\% & 10\%\tablefootmark{a} & \citet{fabian2001} \\
Crystalline silicate (enstatite) & 40\% & 5\%\tablefootmark{a} & \citet{jaeger1998enstatite} \\
Grain-size range (all species) & 0.01--1000 $\mu$m & 0.01--3.0 $\mu$m\tablefootmark{a} & \\
\multicolumn{4}{l}{Power-law index of grain-size distribution} \\
\quad Carbon & $-3.0$ & $-4.2$\tablefootmark{a} & \\
\quad Astrosilicate & $-2.0$ & $-4.2$\tablefootmark{a} & \\
\quad Olivine + forsterite & \makebox[2em][c]{--} & $-4.2$\tablefootmark{a} & \\
\quad Enstatite & $-2.5$ & $-4.2$\tablefootmark{a} & \\
\hline

\multicolumn{4}{l}{Outer component parameters} \\
Inner radius ($R_\mathrm{indisk}$) & 3.0 au & 2.4 au\tablefootmark{a} & \\
Outer radius ($R_\mathrm{disk}$)\tablefootmark{b} & 200 au & 200 au & \\
Scale height ($H$) & 0.06 au & 0.05 au\tablefootmark{a} & \\
Flaring index ($\alpha_\mathrm{fl}$) & 0.3 & 0.3 & \\
Surface density at $R_\mathrm{indisk}$ ($\Sigma$; $\mathrm{g\,cm^{-2}}$) & $3\cdot10^{-3}$ & $2\cdot10^{-3}$\tablefootmark{a} & \\
Exponent of radial density profile ($p$) & $-1.0$ & $-0.5$\tablefootmark{a} & \\
\hline

\multicolumn{4}{l}{Dust species of outer component (mass fraction)} \\
Carbon & 20\% & 25\%\tablefootmark{a} & \citet{jaeger1998carbon} \\
Astrosilicate & 40\% & 40\% & \mbox{\citet{draine1984,laor1993}} \\
Crystalline silicate (olivine + forsterite) & 0\% & 20\%\tablefootmark{a} & \citet{fabian2001} \\
Crystalline silicate (enstatite) & 40\% & 15\%\tablefootmark{a} & \citet{jaeger1998enstatite} \\
Grain-size range (all species) & 0.01--1000 $\mu$m & 0.01--10.0 $\mu$m\tablefootmark{a} & \\
\multicolumn{4}{l}{Power-law index of grain-size distribution} \\
\quad Carbon & $-3.0$ & $-3.4$\tablefootmark{a} & \\
\quad Astrosilicate & $-5.0$ & $-3.4$\tablefootmark{a} & \\
\quad Olivine + forsterite & \makebox[2em][c]{--} & $-3.4$\tablefootmark{a} & \\
\quad Enstatite & $-3.5$ & $-3.4$\tablefootmark{a} & \\
\hline
\end{tabular}

\tablefoot{
\tablefoottext{a}{Parameter values changed relative to the previous model.}
\tablefoottext{b}{Parameters kept fixed in this work.}
}

\end{table*}

\subsection{Spectral energy distribution}
\label{sec:sed}

\begin{figure}[!ht]
\centering
\includegraphics[width=0.45\textwidth]{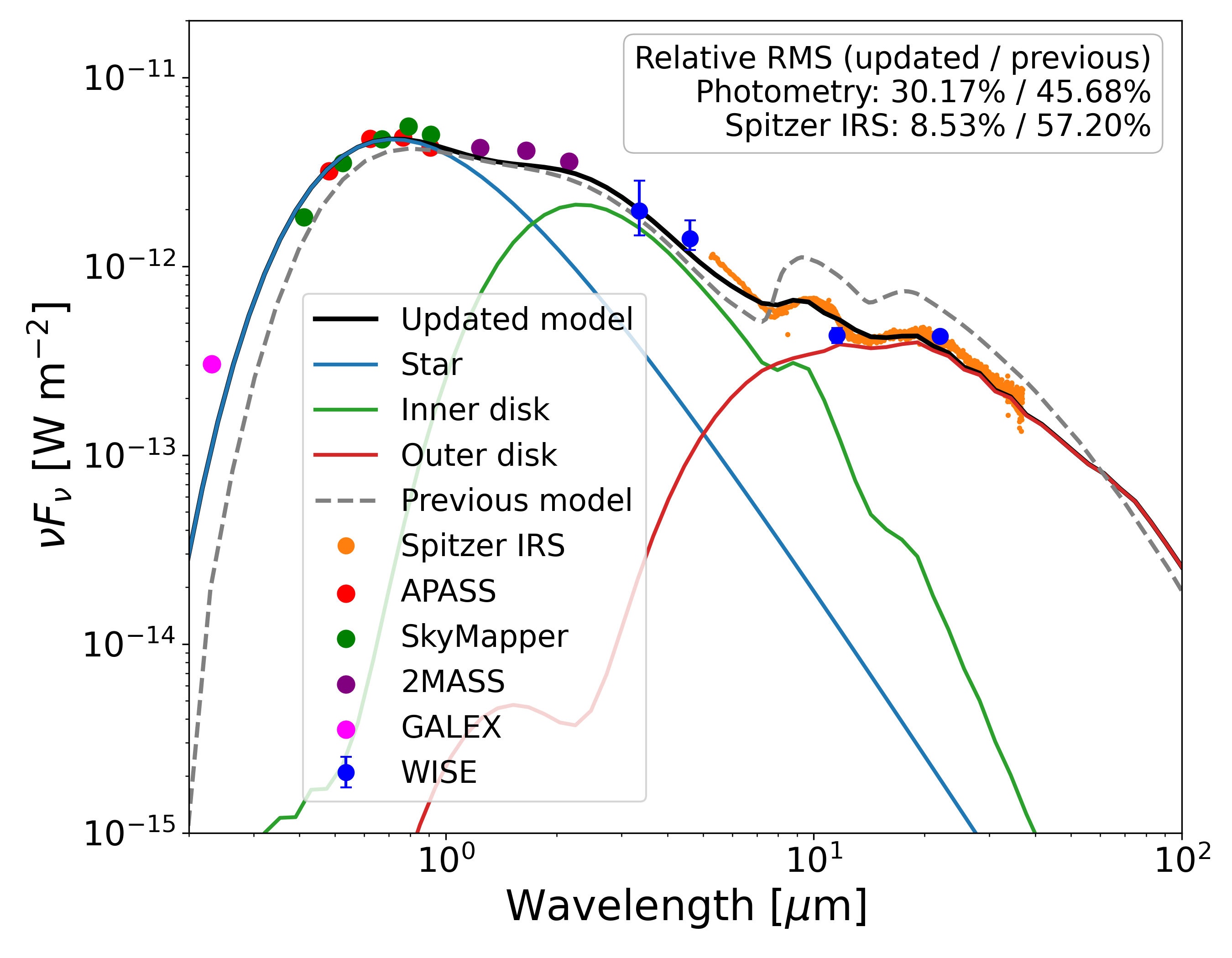}
\caption{Spectral energy distribution of DI~Cha~A.
The black solid curve shows the synthetic SED of the
refined radiative transfer model, while the blue, green,
and red solid curves represent the individual contributions
of the central star, the inner disk, and the outer disk,
respectively. The grey dashed curve represents the model
presented by \citet{juhasz2022}. The coloured symbols
represent the archival photometric and spectroscopic data
compiled by \citet{juhasz2022}. The relative RMS deviations
for both models are indicated separately for the photometric
measurements and the Spitzer IRS spectrum.}
\label{fig:sed}
\end{figure}

Figure~\ref{fig:sed} compares the synthetic SED of the
refined model with the archival photometric measurements
and the Spitzer IRS spectrum compiled by \citet{juhasz2022}.
The individual spectral contributions of the central
star, the inner disk, and the outer disk are also shown. The SED of the previous radiative transfer model is also shown for comparison. As in our previous study, the primary aim of the SED modelling was to reproduce the overall spectral shape rather than to obtain an exact match to the individual flux measurements. The earlier model generally underestimated the observed fluxes at wavelengths shorter than approximately 8~$\mu$m, while overestimating the emission at longer wavelengths. The refined model provides a substantially better reproduction of the overall spectral shape, including the near-infrared excess and the broad silicate emission feature around 10~$\mu$m.

The improvement is also reflected in the relative RMS deviations. For the photometric measurements, the RMS decreased from 45.68\% for the previous model to 30.17\% for the refined model. An even larger improvement was obtained for the Spitzer IRS spectrum, where the RMS decreased from 57.20\% to 8.53\%. Although some differences remain between the model and individual photometric measurements, the refined model reproduces the observed infrared continuum and the main spectral features considerably better than the previous model.

\subsection{Comparison with MATISSE visibilities}

\begin{figure*}[t]
    \centering
    \includegraphics[width=\linewidth]{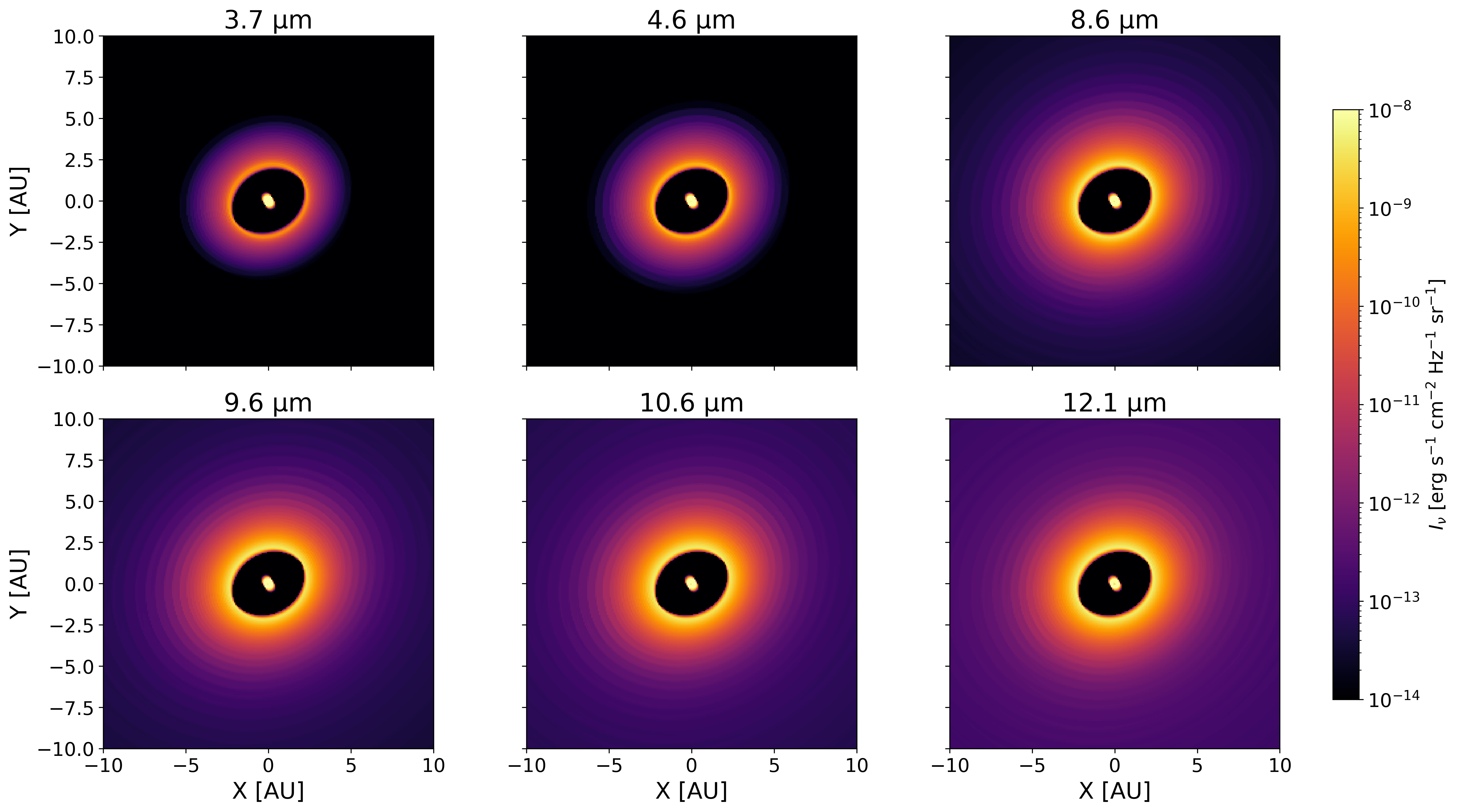}
    \caption{Monochromatic synthetic images of the refined radiative transfer model of DI~Cha~A at 3.7, 4.6, 8.6, 9.6, 10.6, and 12.1~$\mu$m. The panels illustrate the wavelength-dependent spatial distribution of the disk emission. The compact emission within the gap originates from the inner dust component; both disk components share the same inclination and position angle in the model. All panels are shown with the same logarithmic intensity scale and spatial extent.}
    \label{fig:model_images}
\end{figure*}

The wavelength-dependent spatial distribution of the model emission is illustrated in Fig.~\ref{fig:model_images}. At shorter wavelengths, the emission is concentrated towards the compact hot inner dust component. Towards longer wavelengths, the emission becomes progressively more extended, with an increasing contribution from the warm inner region of the outer disk. This change in the spatial distribution is also reflected in the wavelength-dependent interferometric visibilities.

\begin{figure*}[t]
\centering
\includegraphics[width=\linewidth]{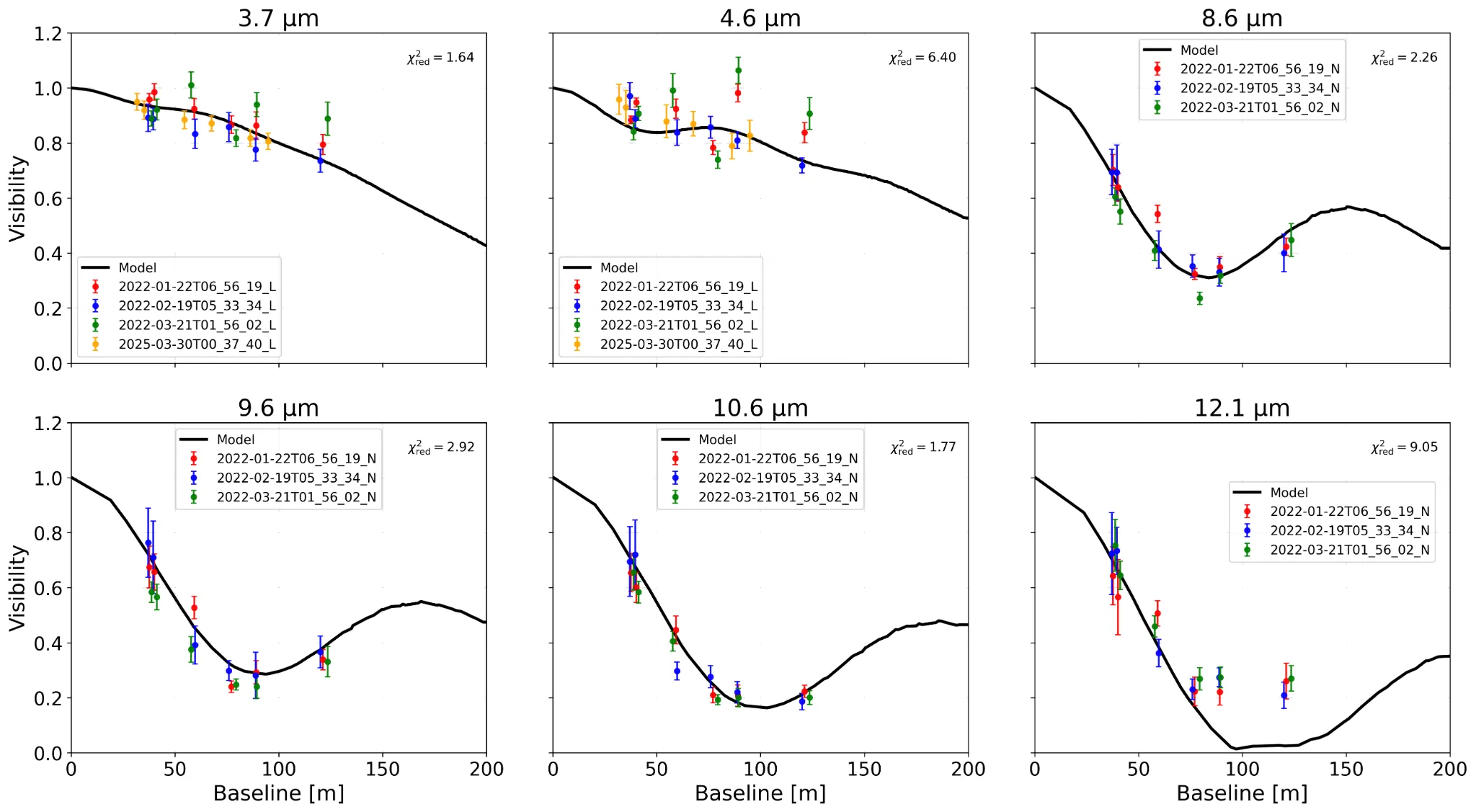}
\caption{Comparison between the observed MATISSE visibility amplitudes and the radiative transfer model of DI~Cha~A at 3.7, 4.6, 8.6, 9.6, 10.6, and 12.1~$\mu$m. The coloured symbols show the interferometric measurements from the individual observing epochs, while the black curves represent the model visibilities. The reduced $\chi^2$ value is indicated in each panel.}
\label{fig:visi6}
\end{figure*}

Figure~\ref{fig:visi6} compares the observed MATISSE visibility amplitudes with the synthetic visibilities of the refined radiative transfer model at the six selected wavelengths.

In the $L$ and $M$ bands, the observed visibilities show a gradual decrease with increasing baseline length. At 3.7~$\mu$m, the model reproduces this trend well, with a reduced $\chi^2$ of 1.64. At 4.6~$\mu$m, the model also follows the observed visibility trend closely, although the reduced $\chi^2$ is higher (6.40). This relatively high value is mainly caused by the scatter among the measured data points rather than a systematic deviation of the model from the observations.

In the $N$ band, the visibility curves show a steeper decrease with baseline length, followed by a minimum and a subsequent increase at longer baselines. At 8.6, 9.6, and 10.6~$\mu$m, the model reproduces the main characteristics of these curves, with reduced $\chi^2$ values between 1.77 and 2.92. In particular, the positions and depths of the visibility minima are broadly consistent with the observations.

The largest discrepancy in the $N$ band occurs at 12.1~$\mu$m, where the reduced $\chi^2$ reaches 9.05. At this wavelength, the model predicts a substantially deeper visibility minimum than observed, particularly at the longer baselines. This remaining discrepancy is investigated in more detail in Sect.~\ref{sec:long_n_discrepancy}.

\section{Discussion}
\label{sec:discussion}
\subsection{A more physically plausible geometry of the inner disk}

\begin{figure}[!h]
    \centering
    \includegraphics[width=\linewidth]{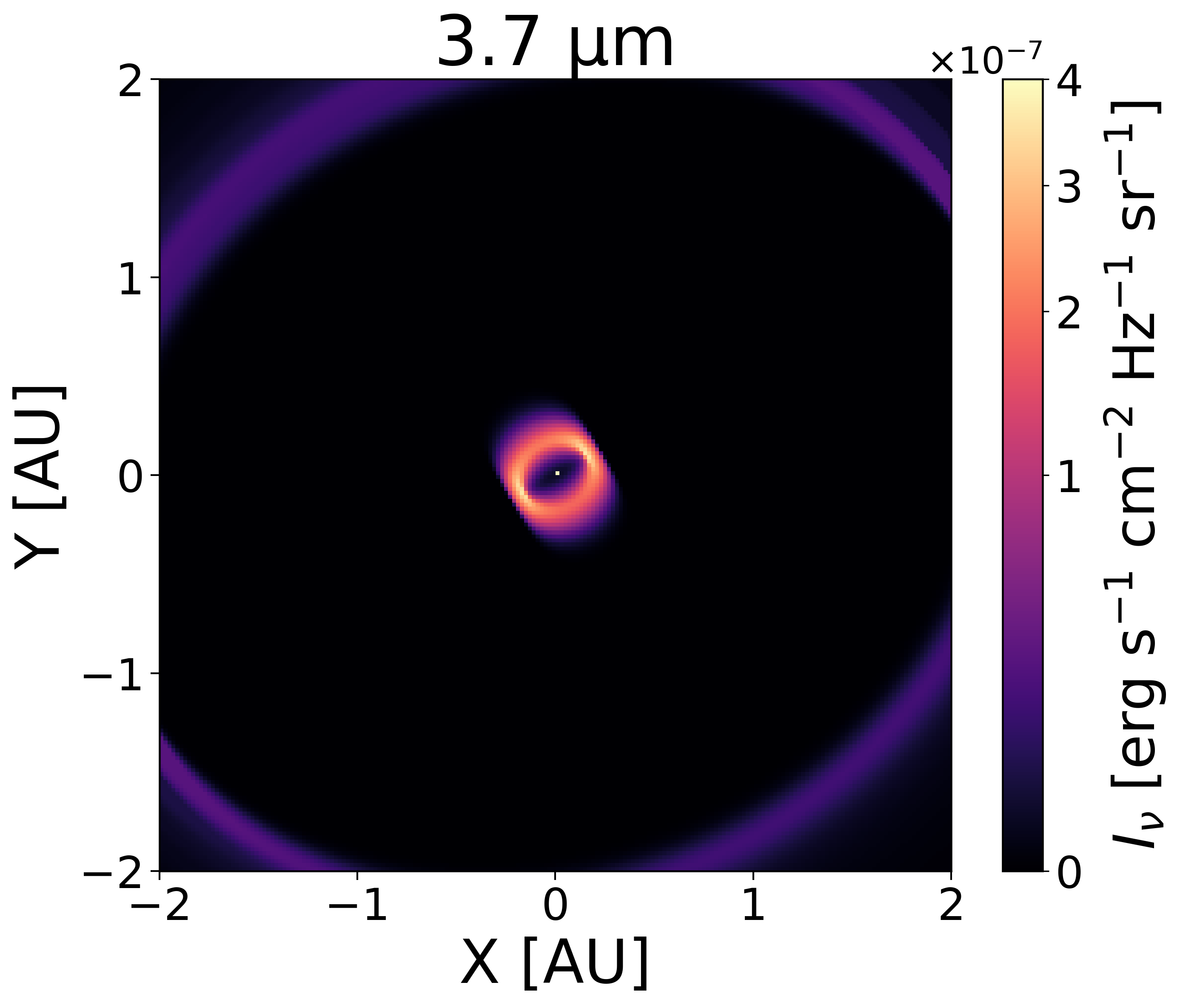}
    \caption{
    Synthetic image of the DI Cha A disk at 3.7~$\mu$m,
    obtained with the RADMC-3D radiative transfer model,
    showing the inner disk and the inner edge of the outer disk
    separated by a wide gap.
    The slightly elongated appearance of the inner disk and
    the two brighter regions on opposite sides are caused
    by the inclination of the disk.
    }
    \label{fig:image_zoom}
\end{figure}

While the overall two-component disk structure is preserved, the geometry of the innermost dust component changes substantially compared with the model of \citet{juhasz2022}. In the previous model, the hot inner component was confined to a very narrow radial range between 0.19 and 0.21~au and required an unusually large relative scale height of $H/r=0.5$. Such a structure differs markedly from a conventional thin circumstellar disk and was described by \citet{juhasz2022} as resembling a vertically extended cylindrical structure or a spherical halo with a large polar opening. In the refined model presented here, the inner dust component extends from approximately 0.19 to 0.25~au, with a scale height of $H=0.05$~au at its inner radius, corresponding to $H/r\approx0.27$. The hot component therefore remains located close to the dust sublimation region but adopts a substantially less vertically extended, more disk-like geometry. The resulting geometry of the inner disk and its separation from the outer disk are illustrated in Fig.~\ref{fig:image_zoom}.

Vertically extended or halo-like components are often introduced in models of young stellar objects to reproduce near-infrared excess emission or interferometric visibilities lower than those predicted by simple disk-rim models \citep[e.g.][]{vinkovic2006,dullemond2010}. Such components may represent optically thin hot dust, scattered stellar light, material located above the disk surface, or other structures not captured by a simple axisymmetric disk prescription \citep[e.g.][]{vinkovic2006,gravity2021}. Their physical interpretation is therefore not unique.

In the previous model of DI~Cha~A, the large vertical extent of the inner component was primarily required to reproduce the near-infrared excess while preserving the radially structured disk inferred from the SED and MIDI observations \citep{juhasz2022}. The available interferometric constraints did not uniquely determine the morphology of this component, and the PIONIER data were used mainly as a consistency check rather than being directly included in the radiative transfer fitting. The new MATISSE $L$-band observations provide substantially stronger spatial constraints on the hot dust emission. Their successful reproduction with a much flatter inner component therefore indicates that the extreme vertical extension required by the earlier model was not uniquely demanded by the source geometry.

Although the revised model adopts a more disk-like inner component, its geometry remains a simplified representation of the dust sublimation region. Detailed radiative transfer calculations predict an extended
and curved inner dust boundary whose morphology depends on
dust sublimation, grain properties, radiative backwarming,
and the local disk density
\citep[e.g.][]{isella2005,kama2009,dullemond2010}. Our parametrised model does not reproduce this sublimation physics self-consistently, and the adopted scale height should therefore not be interpreted as a direct measurement of the hydrostatic scale height or the detailed shape of the sublimation front.

This result does not exclude diffuse material above the disk surface, scattered-light emission, or a dusty wind around DI~Cha~A. Rather, such an additional component is not required by the present interferometric and spectral constraints within our radiative transfer framework. The robust result is therefore the presence and approximate radial location of the hot inner dust component, whereas its previously inferred extreme vertical extent is not required by the new data.

\subsection{Dust properties and spectral constraints}

The simultaneous reproduction of the infrared SED and MATISSE visibilities shows that the adopted dust properties are consistent with the inferred disk geometry. However, the individual dust mass fractions and grain-size distributions are not uniquely constrained. Changes in dust composition, grain sizes, and disk structure can partly compensate for each other, particularly in the SED. The interferometric observations provide additional constraints on the spatial distribution of the emission, but do not completely remove these degeneracies. The adopted dust mixture should therefore be regarded as one physically plausible description of the emitting material rather than a unique determination of its mineralogical composition.

\subsection{The remaining discrepancy at 12.1~$\mu$m}
\label{sec:long_n_discrepancy}

Although the refined model reproduces the main characteristics of the MATISSE visibilities, a significant discrepancy remains at 12.1~$\mu$m, where the model predicts a deeper visibility minimum than observed. Between approximately 8 and 11~$\mu$m, the observed visibilities indicate an increasingly extended emitting region, but this trend does not continue at 12.1~$\mu$m. This suggests that the relative contribution
of the compact emission may be higher at this
wavelength than predicted by the model.

\begin{figure}
    \centering
    \includegraphics[width=\columnwidth]
    {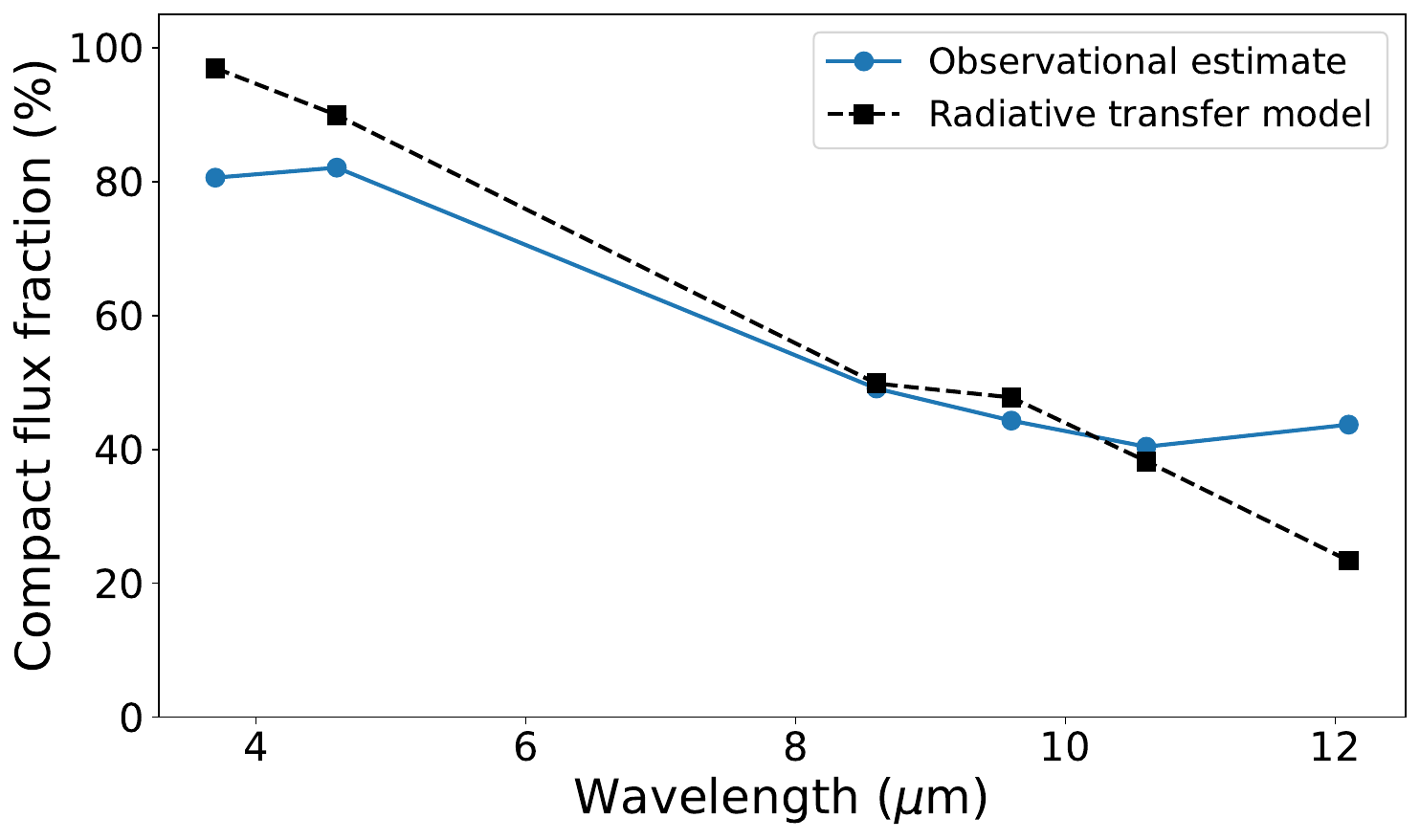}
    \caption{Wavelength dependence of the
    compact flux fraction estimated from the
    interferometric observations (blue circles)
    and derived from the radiative transfer model
    images (black squares).}
    \label{fig:compact_flux_fraction}
\end{figure}

To further investigate the discrepancy at
12.1~$\mu$m, we compared the observational estimates
of the compact flux fraction with those derived from
the radiative transfer model images
(Fig.~\ref{fig:compact_flux_fraction}).
The model compact flux fractions were calculated
by dividing the integrated emission within a
projected radius of 1~au by the total image flux.
Between 8.6 and 10.6~$\mu$m, the estimated and
modelled compact flux fractions differ by less than
four percentage points.
At 12.1~$\mu$m, however, the observational estimate
is approximately 44\%, whereas the model predicts
only 23\%.
This difference suggests that the relative contribution
of the compact emission is underestimated by the model
at this wavelength, which could explain the deeper
visibility minimum predicted by the model. These estimates should be interpreted in the context
of the simplifying geometric assumptions adopted
in the observational analysis.

We investigated several modifications to the dust distribution and opacity properties to explore the origin of this difference. Partially filling the dust-depleted gap did not improve the agreement with the observations, and variations in the grain-size distribution alone did not provide a satisfactory solution. We also explored the inclusion of corundum (Al$_2$O$_3$), which exhibits characteristic opacity features around 12--13~$\mu$m \citep{posch1999}. We primarily introduced corundum into the inner disk component, aiming to increase the contribution of compact emission at 12.1~$\mu$m. However, the amount of corundum required to reproduce the observed visibilities at this wavelength also produced significant emission around 9--10~$\mu$m, degrading the agreement at wavelengths where the original model performed well.

The remaining discrepancy may therefore reflect a more complex wavelength-dependent distribution of the emitting material than our parametrised model can reproduce. Its physical origin remains uncertain, but the mismatch at 12.1~$\mu$m does not by itself invalidate the overall two-component disk structure, which is supported by the observations at other wavelengths.

\subsection{Origin of the gap and dynamical context}

The new MATISSE observations strengthen the evidence for a strongly dust-depleted gap in the inner disk of DI~Cha~A, but its physical origin remains uncertain. Planet-disk interaction is one possible explanation, which we investigated in detail in our previous study \citep{juhasz2022}.

In that work, we explored several possible mechanisms for producing a dust-depleted region. First, we considered the formation of an inner cavity by a system of three planets in a 1:2:4 orbital resonance. However, simple calculations based on their Hill radii resulted in unrealistically large planetary masses. We then performed two-dimensional hydrodynamical simulations to model the interaction between an embedded giant planet and the gas and dust components of the disk. The simulations showed that gas and well-coupled dust particles could flow across the planetary orbit, preventing sufficient depletion of the inner disk. Assuming strong planetary accretion resulted in more significant dust depletion, but did not produce a completely empty cavity. As a third possibility, we investigated the effects of grain growth. Although this process could reduce the amount of small dust grains in the inner disk, it could not explain the formation of a gapped structure with a surviving inner dust ring on its own.

For the gapped disk geometry, a system of multiple planets remains a possible explanation. In our previous study, we also discussed the possible role of a low-viscosity region, commonly referred to as a dead zone. Pressure maxima at the boundaries of such regions can trap dust particles and may help maintain an inner dust ring. However, the low viscosity within the dead zone makes efficient gap clearing difficult. Since the gap dimensions inferred from the present model have not changed substantially compared to our previous results, we did not repeat these calculations. The current observations provide no direct evidence for an embedded planet and do not exclude alternative mechanisms, such as pressure structures or dust evolution processes.

The hierarchical multiple nature of DI~Cha provides an additional dynamical context for the evolution of the disk. Stellar companions can induce disk truncation, warping, and other dynamical perturbations, but the closest known companion, DI~Cha~D, lies at a projected separation of approximately 0.2~arcsec \citep{schmidt2013}, substantially larger than the few-au scale of the gap inferred here. A direct connection between the known companions and the inner disk structure therefore cannot be established from the present observations. Future spatially resolved observations of the gas distribution, together with improved constraints on the orbital architecture of the system, will be important for determining the origin of the gap.

\subsection{Disk structure in a broader context}
\label{sec:comparison}

The disk architecture inferred for DI~Cha~A resembles structures observed in other young stellar systems, although similar dust distributions do not necessarily imply the same physical origin. An interesting comparison is HD~166191, whose infrared excess has been interpreted in the context of both an evolved protoplanetary disk and a debris disk \citep{kennedy2014}. Its infrared variability has been linked to possible collisions between planetary bodies \citep{su2022}, while recent CO observations suggest that the system still retains a gaseous disk \citep{worthen2026}. This illustrates that the presence of warm dust alone cannot establish its origin. Although a collisional origin cannot be excluded for the inner dust component of DI~Cha~A, the present observations provide no evidence favouring this scenario over a primordial disk structure.

Other systems demonstrate that dust-depleted regions do not necessarily imply a corresponding depletion of molecular gas. Observations of SY~Cha with the Mid-Infrared
Instrument (MIRI) aboard the James Webb Space
Telescope (JWST) revealed a molecular gas-rich
inner disk despite the presence of a large cavity
in the millimetre dust continuum \citep{schwarz2024}. Similarly, water vapour has been detected in the inner disk of PDS~70, which is separated from the outer disk by a wide gap \citep{perotti2023}. Although these systems differ from DI~Cha~A in their detailed disk structures, they highlight the importance of combining dust and gas observations.

For DI~Cha~A, the gas distribution within the dust-depleted region remains poorly constrained, as the MATISSE observations primarily trace the infrared-emitting dust. Mid-infrared molecular spectroscopy with JWST/MIRI could provide complementary information through emission from species such as H$_2$O, CO$_2$, HCN, and C$_2$H$_2$. Such observations could help determine whether warm molecular gas is present within the dust-depleted region and provide further constraints on the physical processes responsible for the inner disk structure.

\section{Conclusions}
\label{sec:conclusions}

We revisited the circumstellar disk of DI~Cha~A using new VLTI/MATISSE $L$-, $M$-, and $N$-band observations and refined the radiative transfer model of \citet{juhasz2022}. The new observations provide stronger evidence for a two-component disk structure, consisting of a compact inner dust component extending from approximately 0.19 to 0.25~au and an outer disk starting at approximately 2.4~au, separated by a strongly dust-depleted gap. The simple geometric interpretation of the
observed visibilities independently supports a
characteristic radial scale of 2--3~au for the
extended emission.
The estimated flux fractions indicate that the
compact component dominates the emission in the
$L$ and $M$ bands, whereas the contribution of
the extended component becomes more prominent
in the $N$ band.

The most significant change compared with the previous model concerns the geometry of the hot inner dust component. Its scale height at the inner radius was reduced from 0.095 to 0.05~au, resulting in a substantially more disk-like structure without requiring the extreme vertical extension inferred previously. The refined model provides a substantially improved reproduction of the infrared SED and reproduces the main characteristics of the MATISSE visibilities across the $L$, $M$, and $N$ bands. A discrepancy remains at 12.1~$\mu$m, where the model predicts a deeper visibility minimum than observed.

The coexistence of a compact hot inner dust ring and a wide dust-depleted gap places important constraints on the processes shaping the inner disk. Planet-disk interactions remain a possible explanation for this structure, although other mechanisms cannot be excluded. Future observations of the gas distribution within the gap could help distinguish between these scenarios and provide further insight into the evolution of the terrestrial planet-forming region of DI~Cha~A.

\begin{acknowledgements}

MATISSE was designed, funded and built in close collaboration with ESO, by a consortium composed of institutes in France (J.-L. Lagrange Laboratory -- INSU-CNRS -- C\^ote d’Azur Observatory -- University of C\^ote d'Azur), Germany (MPIA, MPIfR and University of Kiel), the Netherlands (NOVA and University of Leiden), and Austria (University of Vienna). The Konkoly Observatory and Cologne University have also provided some support in the manufacture of the instrument.

Based on observations collected at the European Southern Observatory under ESO programmes 108.22HB001, 108.22KE.001, 114.27GC.013.

The project was supported by the Hungarian OTKA grants K147380.

This research has made use of the services of the ESO Science Archive Facility.

This research has made use of the VizieR catalogue access tool, CDS, Strasbourg, France (DOI : 10.26093/cds/vizier). The original description of the VizieR service was published in 2000, A\&AS 143, 23.

FCSM received financial support from the European Research Council (ERC) under the European Union's Horizon 2020 research and innovation programme (ERC Starting Grant ``Chemtrip'', grant agreement No. 949278).

\end{acknowledgements}

\bibliographystyle{aa}
\bibliography{references}

\clearpage
\onecolumn

\begin{appendix}

\section{MATISSE data}
\label{appendix:figures}

\begin{figure}[!ht]
    \centering
    \includegraphics[
        width=\textwidth,
        height=0.78\textheight,
        keepaspectratio
    ]{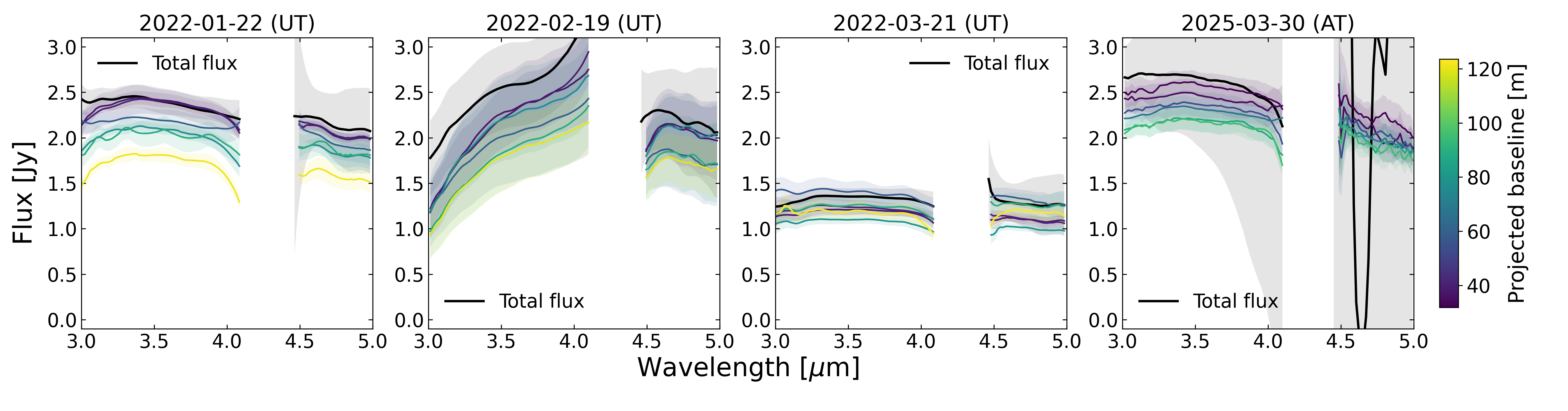}
    \caption{
Total and correlated flux spectra of DI~Cha~A in the MATISSE
$L$- and $M$-band for the four observing epochs. The correlated fluxes
are colour-coded according to the projected baseline length.
Shaded regions indicate the measurement uncertainties.
}
    \label{fig:appendix_1}
\end{figure}

\begin{figure}[!ht]
    \centering
    \includegraphics[
        width=\textwidth,
        height=0.85\textheight,
        keepaspectratio
    ]{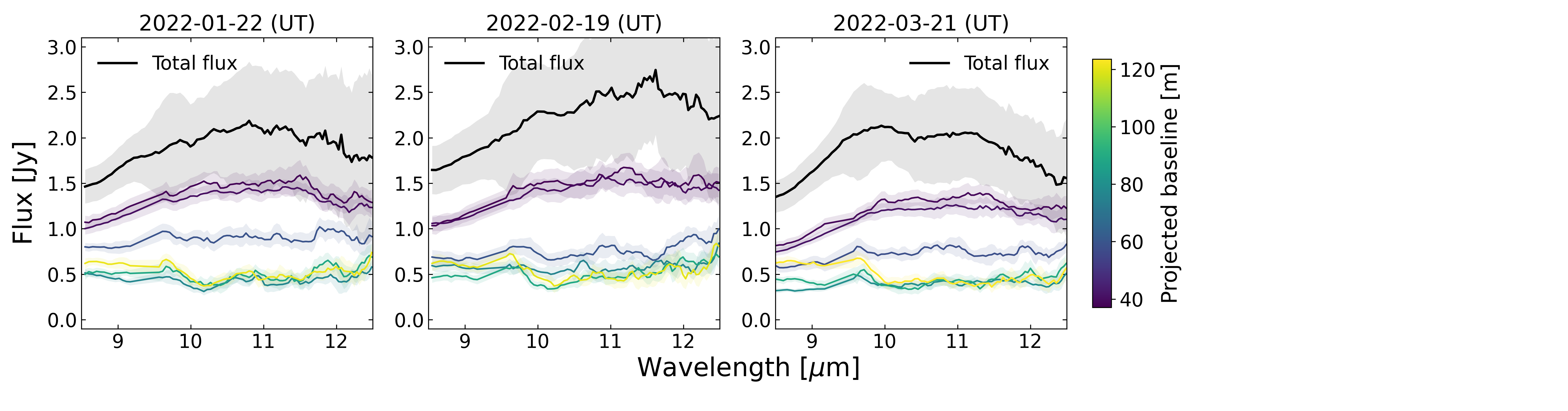}
    \caption{
Total and correlated flux spectra of DI~Cha~A in the MATISSE
$N$ band for the three UT observing epochs. The correlated
fluxes are colour-coded according to the projected baseline
length. Shaded regions indicate the measurement uncertainties.
}
    \label{fig:appendix_2}
\end{figure}

\begin{figure}[!ht]
    \centering
    \includegraphics[
        width=\textwidth,
        height=0.85\textheight,
        keepaspectratio
    ]{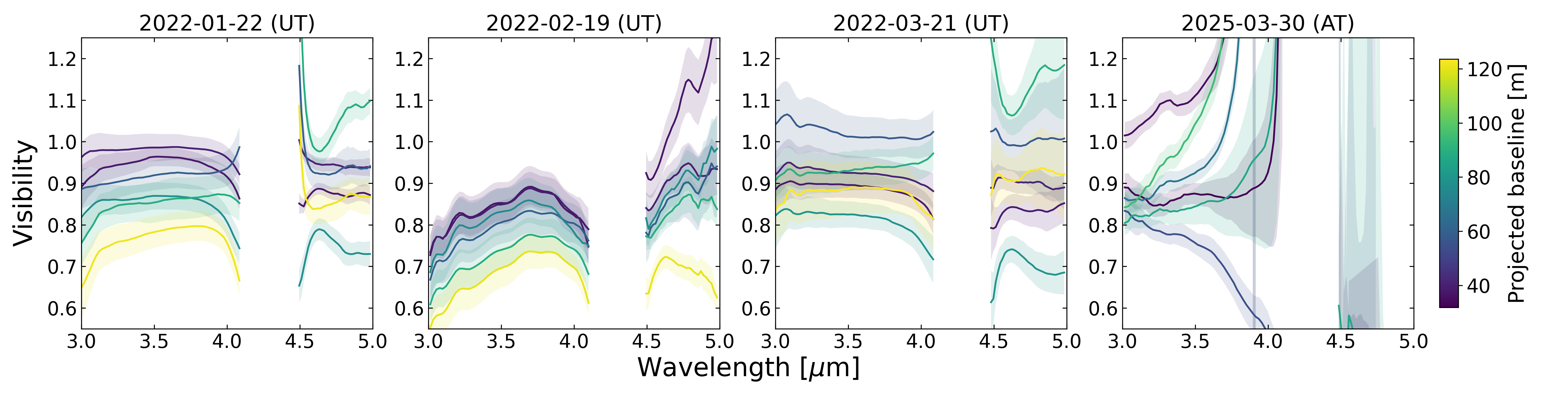}
    \caption{
Spectrally resolved MATISSE $L$- and $M$-band visibilities of
DI~Cha~A for the four observing epochs. The curves are
colour-coded according to the projected baseline length.
Shaded regions indicate the measurement uncertainties.
}
    \label{fig:appendix_3}
\end{figure}

\begin{figure}[!ht]
    \centering
    \includegraphics[
        width=\textwidth,
        height=0.85\textheight,
        keepaspectratio
    ]{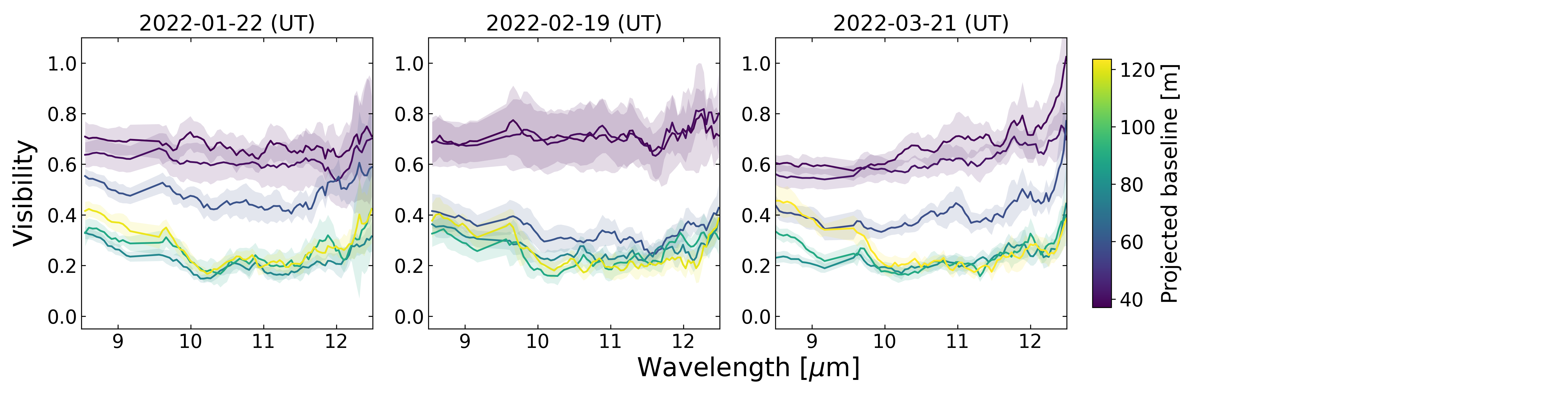}
    \caption{
Spectrally resolved MATISSE $N$-band visibilities of
DI~Cha~A for the three UT observing epochs. The curves
are colour-coded according to the projected baseline length.
Shaded regions indicate the measurement uncertainties.
}
    \label{fig:appendix_4}
\end{figure}

\begin{figure}[!ht]
    \centering
    \includegraphics[
        width=\textwidth,
        height=0.85\textheight,
        keepaspectratio
    ]{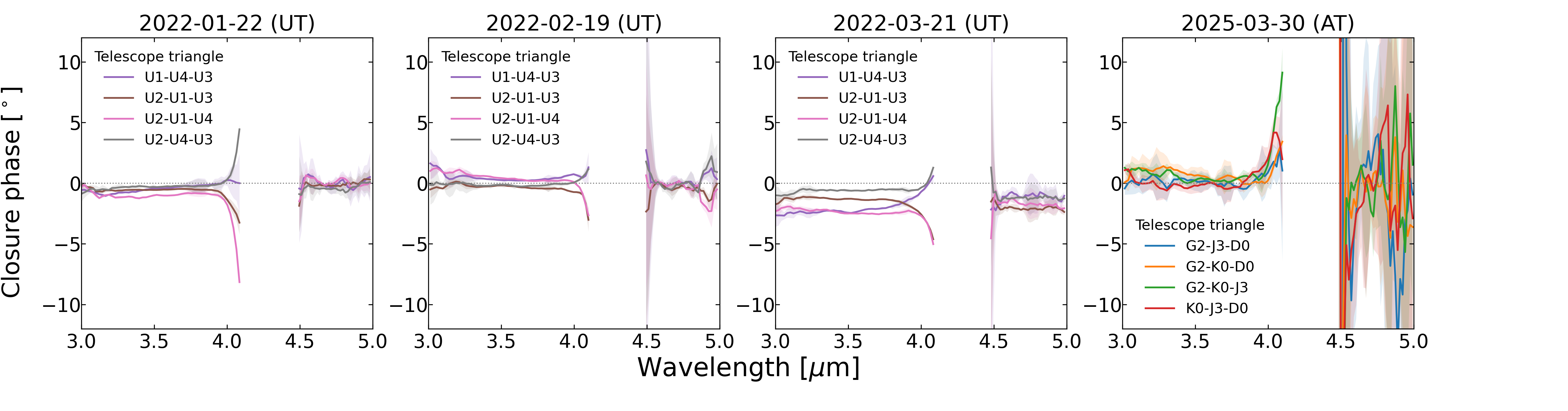}
    \caption{
Spectrally resolved MATISSE $L$- and $M$-band closure phases
of DI~Cha~A for the four observing epochs. The curves
are colour-coded according to the telescope triplet.
Shaded regions indicate the measurement uncertainties.
}
    \label{fig:appendix_5}
\end{figure}

\begin{figure}[!ht]
    \centering
    \includegraphics[
        width=\textwidth,
        height=0.85\textheight,
        keepaspectratio
    ]{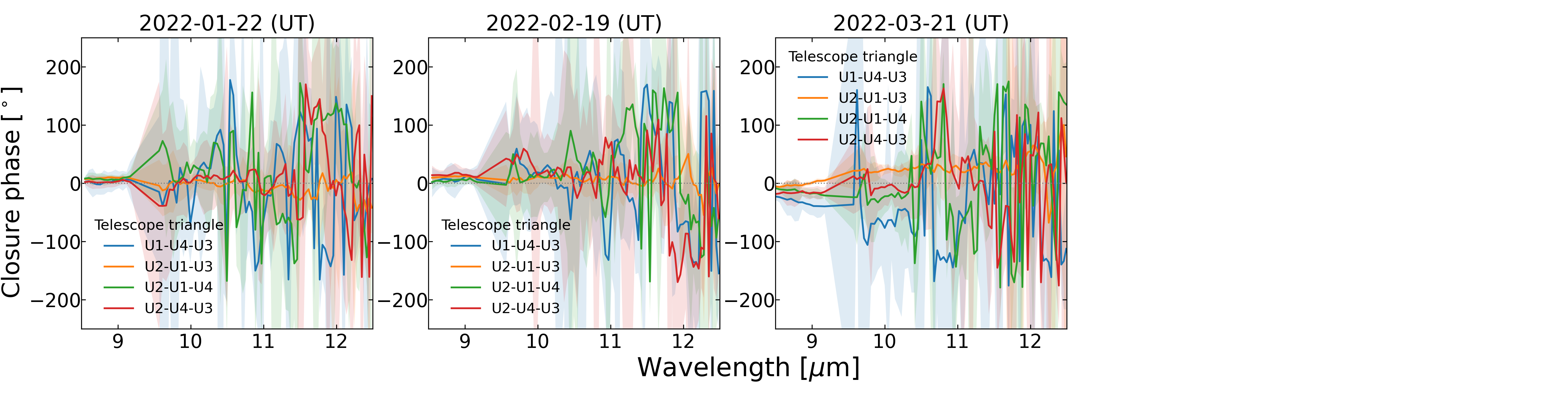}
    \caption{
Spectrally resolved MATISSE $N$-band closure phases
of DI~Cha~A for the three UT observing epochs. The
curves are colour-coded according to the telescope triplet.
Shaded regions indicate the measurement uncertainties.
}
    \label{fig:appendix_6}
\end{figure}

\end{appendix}

\end{document}